\documentclass[ reprint,
superscriptaddress,
nobibnotes,
amsmath,amssymb,
aps,
prx,onecolumn
]{revtex4-2}

\usepackage[utf8]{inputenc}
\usepackage{amsmath}
\usepackage{amsfonts}
\usepackage{amssymb}
\usepackage{graphicx}
\usepackage{color}
\usepackage{txfonts}
\usepackage{float}
\usepackage[titletoc]{appendix}
\usepackage[colorlinks={true}]{hyperref}
\hypersetup{
    citecolor={blue},
    filecolor={blue},
    linkcolor={blue},
    urlcolor={black}
}

\usepackage{graphicx,epsfig,epstopdf}
\usepackage{amsmath} 
\usepackage{bm}
\usepackage{color}
\usepackage{subfig}
\usepackage{caption}
\usepackage{amssymb} 
\DeclareMathAlphabet{\mathcal}{OMS}{cmsy}{m}{n}
\newcommand{\be}{\begin{eqnarray}}
\newcommand{\bc}{\begin{center}}
\newcommand{\ec}{\end{center}}

\newcommand{\nn}{\nonumber}

\newcommand{\ket}[1]{ |#1\rangle}

\usepackage{centernot}
\usepackage{cancel}

\begin{document}
\title{Correlation spectroscopy of cavity coupled atomic Rydberg ensembles via scattering formalism}

\author{Arunangshu Debnath}
%\email{arunangshu.debnath@desy.de}
\email{arunangshu@episteme99.com}
\affiliation{Episteme99 UG, Hamburg, Germany}

\begin{abstract}
Cavity-coupled, driven atomic Rydberg ensembles are recognized as suitable platforms for generating tailored nonlinear optical responses. Cooperative effects arising from Rydberg-Rydberg van der Waals interactions, which induce a blockade, along with external modulation make these systems versatile platforms for the quantum-state engineering of incoming optical fields. Starting from a microscopic theory, we extend previous results by mapping the dynamics of these systems, in the dense-ensemble limit, onto an effective cavity-coupled nonlinear oscillator model. We demonstrate that a class of four-wave-mixing signals can be systematically derived using the effective model. The resulting signal expressions, presented in the integral form, directly relate the nonlinear optical response to the effective cavity-modulated Rydberg nonlinearity parameters. This theoretical framework can be used for predictive modeling in the presence of dissipation and for general incoming optical fields.
\end{abstract}

\maketitle
\date{\today}

\section{Introduction}
For the realization of scalable quantum networks and optical quantum information processing, the ability to generate, manipulate, and detect nonlinear optical signals is crucial. Optical photons represent ideal carriers for long-distance quantum communication, yet they do not directly interact with one another in vacuum. Implementing deterministic photonic two-qubit gates, single-photon switches, or non-classical light sources therefore requires mediating effective photon-photon interactions through a strongly nonlinear optical medium. In conventional nonlinear optics, dispersive Kerr nonlinearities arising from non-interacting atomic ensembles exhibiting electromagnetically induced transparency (EIT) are of practical interest. However, the resulting interactions are too weak to induce significant nonlinearities at the single- or few-photon level. This limitation is circumvented by using an optically active medium with a tunable refractive index that acts as a platform for tailored wave mixing. Collective atomic excitations in interacting Rydberg ensembles provide such a medium \cite{nguyen2023quantum, bombieri2025quantum, grankin2014quantum, grankin2015quantum}.\\
In an electromagnetically induced transparency (EIT) configuration, a weak probe field and a strong control laser coherently couple an atomic ground state to a long-lived, highly excited Rydberg state via an intermediate state. Strong, long-range van der Waals interactions in these systems result in a Rydberg blockade, which prevents the excitation of neighboring atoms within an effective blockade radius. This effect originates from the fact that exciting a single atom to a Rydberg state shifts the energy levels of all neighboring atoms out of resonance with the driving fields. This phenomenon has been widely used in designing analog quantum computing platforms \cite{beterov2011deterministic, cidrim2020photon, kumlin2023quantum, shao2024rydberg, an2025entangling, debnath2013dynamics}.
In this article, we revisit the earlier proposal of enhancing interactions in a strongly interacting Rydberg ensemble using an optical resonator, and we develop a microscopic model of its nonlinear optical response via a quasiparticle scattering formalism. Limiting our analysis to two-photon-induced four-wave-mixing signals, we show that starting from a microscopic Hamiltonian, expressions for the photon-echo and transient-grating signals can be systematically derived. The formalism also incorporates dephasing, which actively alters the nonlinear response properties.
In Sec.~\ref{sec:theory}, we introduce the Hamiltonian for a driven Rydberg ensemble in the presence of cavity coupling and Rydberg-Rydberg interactions, and we outline the key assumptions. We show that under physically motivated approximations, this model can be mapped onto a cavity-coupled effective bosonic model, from which we derive the Green's functions and relevant spectroscopic quantities. In Sec.~\ref{sec:conclusion}, we summarize our results and discuss the broader relevance of this microscopic model and its effective limit. 
\section{Theory}\label{sec:theory}
We consider an ensemble of neutral atoms coupled to a cavity mode For each of the $N$ atom in ensemble, we consider the ground, intermediate and Rydberg states, denoted  \(\{|g\rangle,|e\rangle,|f\rangle\}\), with corresponding energies as $E_g, E_e, E_f$, respectively. We assume that The lower transition, \(|g\rangle\leftrightarrow|e\rangle\), is driven by a weak probe field of frequency \(\omega_p\) mediated via a cavity mode, while the upper transition, \(|e\rangle\leftrightarrow|f\rangle\), is coupled to a strong control field of frequency \(\omega_{c}\). These collective excitations in the ensemble represent Rydberg superatoms: atomic ensembles within individual Rydberg blockade spheres that respond collectively to the applied fields. We begin with a general Hamiltonian describing resonator-mode-coupled, driven Rydberg atoms, given by 
\begin{align}
    H &=\omega_{e}\sum_{n=1}^{N}X_{ee}^{(n)}+\omega_{f}\sum_{n=1}^{N}X_{ff}^{(n)} +\sum_{m<n=1}^{N}\kappa_{mn}X_{ff}^{(m)}X_{ff}^{(n)} \nonumber \\
   &+[\omega_{c}a^{\dag}a
   +\sum_{n=1}^{N} g(a+a^{\dag})(X_{eg}^{(n)}+X_{ge}^{(n)}) \nn\\&
   +2\alpha \cos(\omega_{p}t)(a+a^{\dag})+\Omega_{c}\cos(\omega_{c}t)\sum_{n=1}^{N}(X_{fe}^{(n)}+X_{ef}^{(n)})
\end{align}
where we assume that the low finesse cavity mode allows the dispersive atom–field interaction and is being pumped by weak external laser sources. The probe field drives the cavity at an amplitude \(\alpha\). We denote by \(g\) the coupling strength between the cavity mode and the \(|g\rangle\leftrightarrow|e\rangle\) transition. \(\Omega_{c}\) the Rabi frequency of the strong control field with \(|e\rangle\leftrightarrow|f\rangle\) transition.
we can perform the Rotating Wave Approximation to get 
\begin{align}
    &\tilde{H}_{} =-\Delta_{e}\sum_{n=1}^{N}X_{ee}^{(n)}-\Delta_{r}\sum_{n=1}^{N}X_{ff}^{(n)} \nonumber \\
    &+\frac{\Omega_{c}}{2}\sum_{n=1}^{N}(X_{re}^{(n)}+X_{er}^{(n)})+\sum_{m<n=1}^{N}\kappa_{mn}X_{ff}^{(m)}X_{ff}^{(n)} \nn \\
    &-\Delta_{c}a^{\dag}a+\alpha(a+a^{\dag})  +\sum_{n=1}^{N} g(aX_{eg}^{(n)}+a^{\dag}X_{ge}^{(n)}) 
\end{align}
where we define $\Delta_{e}\equiv(\omega_{p}-\omega_{e})$, $\Delta_{c}\equiv(\omega_{p}-\omega_{c})$ and $\Delta_{f}\equiv(\omega_{p}+\omega_{c}-\omega_{f})$, detuning between pump laser and intermediate and Rydberg states and that of cavity, respectively. 
The adiabatic elimination of the intermediate state leads to the effective Hamiltonian 
\begin{align}
\tilde{H} & =  -\tilde{\Delta}_{r}\left(\sum_{n=1}^{N}X_{ff}^{\left(n\right)}\right)+\sum_{m<n=1}^{N}\kappa_{mn}X_{ff}^{\left(m\right)}X_{ff}^{\left(n\right)} \nn\\
 &   -\tilde{\Delta}_{c}a^{\dag}a+\alpha\left(a+a^{\dag}\right)+ g_{\mathrm{eff}}\left\{ a\left(\sum_{n=1}^{N}X_{rg}^{\left(n\right)}\right)+h.c.\right\} 
\end{align}
Due to the blockade condition, the excitation is shared among all atomic sites. The atomic ensemble is assumed to form a fractional distribution of superatoms, each of which can be represented by an effective spin-$1/2$ system consisting of two states: a ground state $\ket{-}$ and a symmetric, singly excited Rydberg state $\ket{+}$. In previous works, it was shown that such fractional superatoms for a dense ensemble allows spin to Boson mapping, reducing the complexeities of the system dynamics significantly.
We also assume the existence of that for a large number of such fractional ensembles, leading to the Hamiltonian
\begin{align}
    \tilde{H} &= -\tilde{\Delta}_{c}a^{\dag} a -\tilde{\Delta}_{r}b^{\dag}b-\frac{\tilde{\kappa}}{2}b^{\dag}b^{\dag}bb \nn\\&
    + g_{eff}\sqrt{N}(ab^{\dag}+a^{\dag}b) 
    +\alpha(a+a^{\dag})
\end{align}
The first, second, and fourth terms represent the linear part of the Hamiltonian, while the third term arises from the nonlinearity of the collective Rydberg excitations. The effective coupling between the resonator mode and the Rydberg excitations is described by the fourth term, and the driving of the resonator mode by an external laser is described by the fifth term. Both the cavity mode and collective exciton operators obey bosonic commutation relations.\\
Since the cavity mode and collective exciton operators can exchange excitations at arbitrary rates which are determined by the coupling strengths, the polariton basis provides a convenient choice for interpreting the dynamics.
The effective Hamiltonian can be transformed into the polariton basis using Hopfield basis transformation, which expresses the bare cavity photon ($a$) and collective Rydberg excitation ($b$) in terms of the polariton operators
\begin{align} 
a &= u P_L + v P_U \\ 
b &= -v P_L + u P_U 
\end{align}
where the Hopfield coefficients $u \equiv \cos\theta$ and $v \equiv \sin\theta$ satisfy $u^2 + v^2 = 1$. We have $\tan(2\theta) = \frac{2G}{\delta}$, $u^2 = \frac{1}{2}\left(1 + \frac{\delta}{\sqrt{\delta^2 + 4G^2}}\right)$ and $v^2 = \frac{1}{2}\left(1 - \frac{\delta}{\sqrt{\delta^2 + 4G^2}}\right)$.
The transformation diagonalizes the linear part of the Hamiltonian and yields 
\begin{align}
    \tilde{H}_{\text{lin}} &= \omega_L P_L^\dag P_L + \omega_U P_U^\dag P_U
\end{align}
where $\omega_{L,U} = -\frac{\tilde{\Delta}_c + \tilde{\Delta}_r}{2} \mp \frac{1}{2}\sqrt{(\tilde{\Delta}_c - \tilde{\Delta}_r)^2 + 4g_{\text{eff}}^2 N}$.
Similarly, the coherent driving term transforms into
\begin{equation}
\tilde{H}_{\text{drive}} = \alpha u (P_L + P_L^\dag) + \alpha v (P_U + P_U^\dag).
\end{equation}
The nonlinearity term requires substituting $b = -v P_L + u P_U$ and $b^\dag = -v P_L^\dag + u P_U^\dag$ into $\tilde{H}_{\text{int}} = -(\tilde{\kappa}/2) b^\dag b^\dag b b$. Using the commutation relations, we obtain
%\begin{widetext}
    \begin{align} 
\tilde{H}_{\text{int}} &= 
-\frac{1}{2}\tilde{\kappa} v^4 P_L^\dag P_L^\dag P_L P_L  
 -\frac{1}{2}\tilde{\kappa} u^4 P_U^\dag P_U^\dag P_U P_U  \nn\\&
 -2\tilde{\kappa} u^2 v^2 P_L^\dag P_U^\dag P_L P_U  
 +\tilde{\kappa} u v^3 P_L^\dag P_L^\dag P_L P_U  \nn\\&
 +\tilde{\kappa} u^3 v P_L^\dag P_U^\dag P_U P_U  
 +\tilde{\kappa} u v^3 P_U^\dag P_L^\dag P_L P_L  \nn\\&
 +\tilde{\kappa} u^3 v P_U^\dag P_U^\dag P_U P_L  
-\frac{1}{2}\tilde{\kappa} u^2 v^2 P_L^\dag P_L^\dag P_U P_U  \nn\\&
 -\frac{1}{2}\tilde{\kappa} u^2 v^2 P_U^\dag P_U^\dag P_L P_L  
\end{align}
%\end{widetext}
%
Here, the first two terms, represent self-Kerr interactions, in which the emitter nonlinearity is mapped onto intrabranch polariton-polariton blockade-induced energy shifts for the lower ($P_L$, $\propto v^4$) and upper ($P_U$, $\propto u^4$) polaritons. The third term, Eq.~(1c), represents the cross-Kerr interaction, originating from a density-density dispersive shift ($\propto 2u^2v^2$) between the lower and upper polaritons. The next four terms describe interbranch polariton scattering, while the final two terms represent parametric pair scattering, which governs the coherent conversion of two upper polaritons into two lower polaritons (and vice versa) \cite{ debnath2026coherent, debnath2026nee}.
For the driving term, we obtain
\begin{align}
\tilde{H}_{\text{drive}} &= \alpha \left[ (u P_L + v P_U) + (u P_L^\dag + v P_U^\dag) \right] \nonumber \\
&= \alpha u (P_L + P_L^\dag) + \alpha v (P_U + P_U^\dag).
\end{align}
In the limiting case where the polariton branches can be resolved by frequency selection,
\begin{equation}
\tilde{H}_{\text{eff}} \approx \omega_L P_L^\dag P_L - \frac{1}{2}\tilde{\kappa} v^4 P_L^\dag P_L^\dag P_L P_L + \alpha u (P_L + P_L^\dag).
\end{equation}
We work with the Hamiltonian where polariton nonlineairies are partially retained leading to
\begin{align}
    \tilde{H}_{\text{r}} &= \omega_L P_L^\dag P_L + \omega_U P_U^\dag P_U \nn\\
    & -\frac{1}{2}\tilde{\kappa} v^4 P_L^\dag P_L^\dag P_L P_L  
 -\frac{1}{2}\tilde{\kappa} u^4 P_U^\dag P_U^\dag P_U P_U  \nn\\&
-\frac{1}{2}\tilde{\kappa} u^2 v^2 P_L^\dag P_L^\dag P_U P_U  
 -\frac{1}{2}\tilde{\kappa} u^2 v^2 P_U^\dag P_U^\dag P_L P_L  \nn\\&
 + \alpha u (P_L + P_L^\dag) + \alpha v (P_U + P_U^\dag)
\end{align}
The dynamics of the polariton modes, which encode information about the underlying cavity-dressed Rydberg ensembles via various processes, can be investigated by monitoring the nonlinear optical response. The simplest nonlinear optical response is encoded in the two-photon absorption signal, which we evaluate using a scattering formulation. The single-polariton dynamics is described by
\begin{align}
G_{e}(\omega) &\equiv \frac{1}{\omega-E_{e}+i\gamma_{e}} 
\end{align}
where the poles are given by the eigenvalues $Ea_{\alpha}$ and corresponding dephasing parameters $\Gamma_{\alpha}$. The single-polariton basis is convenient for capturing higher-order polariton interactions. The two-polariton Green's fucntion is given by
\begin{align}
    G_{e_{2}e_{1}}^{(0)}(\Omega) &\equiv \frac{1}{\Omega-E_{e_{2}}-E_{e_{1}}+i\gamma_{e_{2}}+i\gamma_{e_{1}}}
\end{align}
They are related by $G_{e'e}^{(0)}(\omega) = i\int\frac{d\omega'}{2\pi}G_{e}(\omega')G_{e'}(\omega-\omega') $. Polariton-polariton scattering can be modeled using a Bethe-Salpeter-like equation that describes the scattering of two polaritons via nonlinearity terms acting as an effective potential. The integral equation is given by
\begin{align}\label{eqn:g2}
    & G_{mnkl}^{(2)}(\tau) = G_{mnkl}^{(2,0)}(\tau) +\int_{0}^{\tau}d\tau'\int_{0}^{\tau'}d\tau_{}'' \nn\\&
    \quad G_{mnm'n'}^{(2,0)}(\tau-\tau')\Gamma_{m'n'k'l'}(\tau'-\tau_{}'')G_{k'l'kl}^{(2,0)}(\tau_{}'')
\end{align}
The scattering matrix, in the frequency domain, takes the form
\begin{align}\label{eqn:gamop}
   \Gamma(\omega) &=-iV(1+iG^{(2,0)}(\omega)V)^{-1}. 
\end{align}
We note that the polariton-mode nonlinearity contributes to two-photon absorption as well as other nonlinear optical signals, such as photon echo, transient gratings, and double-quantum coherence. Within the scattering formalism, the contributions to the signal arising from this nonlinearity are captured by the scattering matrix. The expressions of these first two signals are given by
\begin{align} 
& S_{\boldsymbol{k}_{\mathrm{I}}}^{(\mathrm{QP})}(\Omega_3, \Omega_2, \Omega_1) = -2 \sum_{e_4 e_3 e_2 e_1} \sum_{e' e''} \nn\\&
(d_{e_4}^* \cdot E_4^*(\epsilon_{e_4} - \omega_s)) (d_{e_3} \cdot E_3(\epsilon_{e_3} - \omega_3)) \nn\\ 
&\times (d_{e_2} \cdot E_2(\epsilon_{e_2} - \omega_2)) (d_{e_1}^* \cdot E_1^*(\epsilon_{e_1} - \omega_1)) \nn\\ &\times G_{e_4}(\Omega_3) \Gamma_{e_4 e', e_3 e''}(\Omega_3 + \epsilon_{e'} + i\gamma_{e'}) \nn\\ &\times G_{e_3 e''}^{(0)}(\Omega_3 + \epsilon_{e'} + i\gamma_{e'}) G_{e'' e', e_2 e_1}^{(N)}(\Omega_2) G_{e_1}^*(-\Omega_1) 
\end{align}

\begin{align} 
& S_{\boldsymbol{k}_{\mathrm{II}}}^{(\mathrm{QP})}(\Omega_3, \Omega_2, \Omega_1) = -2 \sum_{e_4 e_3 e_2 e_1} \sum_{e' e''} \nn\\&
(d_{e_4}^* \cdot E_4^*(\epsilon_{e_4} - \omega_s)) (d_{e_3} \cdot E_3(\epsilon_{e_3} - \omega_3)) \nn\\
&\times (d_{e_2}^* \cdot E_2^*(\epsilon_{e_2} - \omega_2)) (d_{e_1} \cdot E_1(\epsilon_{e_1} - \omega_1)) \nn\\
&\times G_{e_4}(\Omega_3) \Gamma_{e_4 e'', e_3 e'}(\Omega_3 + \epsilon_{e''} + i\gamma_{e''}) \nn\\ &\times G_{e_3 e'}^{(0)}(\Omega_3 + \epsilon_{e''} + i\gamma_{e''}) G_{e' e'', e_1 e_2}^{(N)}(\Omega_2) G_{e_1}(\Omega_1)
\end{align}
The two-photon absorption signal is given by
\begin{align}
& \chi^{(3)}(-\omega_{s};\omega_{1},\omega_{2},\omega_{3}) = -\frac{1}{6}\sum_{\text{perm}}\sum_{e_{1}e_{2}e_{3}e_{4}}d_{e_{1}}d_{e_{2}}d_{e_{3}}^{*}d_{e_{4}}^{*} \nonumber \\
&\quad \times G_{e_{1}}(\omega_{s})G_{e_{2}}^{*}(-\omega_{2})G_{e_{3}}(\omega_{1}) \nonumber \\
&\quad \times G_{e_{4}}(\omega_{3})\overline{\Gamma}_{e_{1}e_{2},e_{3}e_{4}}(\omega_{1}+\omega_{3}) + \text{c.}^{\prime}\text{c.}^{\prime}
\end{align}
These integral expressions can be used to simulate various four-wave-mixing optical signals for general pulse shapes and in the presence of dephasing. The correlation spectrogram is typically plotted using two frequency axes that are the Fourier transforms of the delay times \cite{debnath2023theory, debnath2026photon, debnath2026theoretical, debnath2026entangled}.

\section{Conclusions}\label{sec:conclusion}
In this article, we have presented a theoretical formalism describing the dynamics of an atomic Rydberg ensemble simultaneously driven by strong and weak laser fields in the presence of Rydberg-Rydberg van der Waals interactions. The atomic ensemble is collectively coupled via a cavity. The van der Waals interactions give rise to the Rydberg blockade and lead to the formation of fractional superatoms, which, in the dense-ensemble regime, can be mapped onto an effective bosonic model. Taking this bosonic model as a starting point, we showed that an effective polariton basis can be defined, allowing the nonlinear response of the system to be systematically calculated. Specifically, we derived three optical signals relevant to four-wave-mixing spectroscopy that can probe the nonlinearity of the Rydberg medium.\\
In general, generating a tailored optical response via medium engineering can modulate incoming photon modes and give rise to a host of interesting phenomena. In quantum technologies, this capability is of particular interest as it enables the tailoring of photon statistics. The microscopic theory presented in this work relates mode-resolved optical properties directly to the underlying medium parameters, providing deeper insight into the origin of these nonlinear interactions \cite{jiao2025single, baum2022optical, georgakopoulos2019theory, qiu2026loading}.

\begin{acknowledgments}
A.D. acknowledges funding from IFB (Hamburgische Investitions- und Förderbank), Hamburg, and infrastructure facilities made available via Start-up Labs Bahrenfeld, Hamburg, Germany.
\end{acknowledgments}

\bibliography{apssamp}

@article{grankin2015quantum,
  title={Quantum-optical nonlinearities induced by Rydberg-Rydberg interactions: A perturbative approach},
  author={Grankin, A and Brion, E and Bimbard, E and Boddeda, R and Usmani, I and Ourjoumtsev, A and Grangier, Philippe},
  journal={Physical Review A},
  volume={92},
  number={4},
  pages={043841},
  year={2015},
  publisher={American Physical Society}
}

@article{nguyen2023quantum,
  title={Quantum optimization with arbitrary connectivity using Rydberg atom arrays},
  author={Nguyen, Minh-Thi and Liu, Jin-Guo and Wurtz, Jonathan and Lukin, Mikhail D and Wang, Sheng-Tao and Pichler, Hannes},
  journal={PRX Quantum},
  volume={4},
  number={1},
  pages={010316},
  year={2023},
  publisher={American Physical Society}
}

@article{kumlin2023quantum,
  title={Quantum optics with Rydberg superatoms},
  author={Kumlin, Jan and Braun, Christoph and Tresp, Christoph and Stiesdal, Nina and Hofferberth, Sebastian and Paris-Mandoki, Asaf},
  journal={Journal of Physics Communications},
  volume={7},
  number={5},
  pages={052001},
  year={2023},
  publisher={IOP Publishing}
}

@article{grankin2014quantum,
  title={Quantum statistics of light transmitted through an intracavity Rydberg medium},
  author={Grankin, Andrey and Brion, E and Bimbard, Erwan and Boddeda, Rajiv and Usmani, Imam and Ourjoumtsev, Alexei and Grangier, Philippe},
  journal={New Journal of Physics},
  volume={16},
  number={4},
  pages={043020},
  year={2014},
  publisher={IOP Publishing}
}

@article{cidrim2020photon,
  title={Photon blockade with ground-state neutral atoms},
  author={Cidrim, Andr{\'e} and do Espirito Santo, TS and Schachenmayer, J and Kaiser, Robin and Bachelard, Romain},
  journal={Physical Review Letters},
  volume={125},
  number={7},
  pages={073601},
  year={2020},
  publisher={APS}
}

@article{bombieri2025quantum,
  title={Quantum adiabatic optimization with Rydberg arrays: Localization phenomena and encoding strategies},
  author={Bombieri, Lisa and Zeng, Zhongda and Tricarico, Roberto and Lin, Rui and Notarnicola, Simone and Cain, Madelyn and Lukin, Mikhail D and Pichler, Hannes},
  journal={PRX Quantum},
  volume={6},
  number={2},
  pages={020306},
  year={2025},
  publisher={American Physical Society}
}

@article{beterov2011deterministic,
  title={Deterministic single-atom excitation via adiabatic passage and Rydberg blockade},
  author={Beterov, II and Tretyakov, DB and Entin, VM and Yakshina, EA and Ryabtsev, II and MacCormick, C and Bergamini, S},
  journal={Physical Review A—Atomic, Molecular, and Optical Physics},
  volume={84},
  number={2},
  pages={023413},
  year={2011},
  publisher={APS}
}

@article{shao2024rydberg,
  title={Rydberg superatoms: An artificial quantum system for quantum information processing and quantum optics},
  author={Shao, Xiao-Qiang and Su, Shi-Lei and Li, Lin and Nath, Rejish and Wu, Jin-Hui and Li, Weibin},
  journal={Applied Physics Reviews},
  volume={11},
  number={3},
  year={2024},
  publisher={AIP Publishing}
}

@article{an2025entangling,
  title={Entangling two Rydberg superatoms via heralded storage},
  author={An, Zi-Ye and Lu, Bo-Wei and Li, Jun and Yang, Chao-Wei and Li, Li and Bao, Xiao-Hui and Pan, Jian-Wei},
  journal={Physical Review Letters},
  volume={134},
  number={23},
  pages={230803},
  year={2025},
  publisher={APS}
}

@article{debnath2026theoretical,
  title={Theoretical estimation of nonlinear response function and ultrafast optical spectroscopy of nitrogen vacancy centers},
  author={Debnath, Arunangshu},
  journal={arXiv preprint arXiv:2611.01326},
  year={2026}
}

@article{debnath2023theory,
  author={Debnath, Arunangshu and Santra, Robin},
  journal={Physical review research},
  volume={5},
  number={2},
  pages={023158},
  year={2023},
  publisher={APS}
}

@phdthesis{debnath2013dynamics,
  title={Dynamics and control of open quantum systems: applications to exciton dynamics in quantum dots and vibrational dynamics in carboxyhemoglobin},
  author={Debnath, Arunangshu},
  year={2013},
  school={Universit{\'e} de Toulouse, Universit{\'e} Toulouse III-Paul Sabatier}
}

@article{debnath2026entangled,
  title={Entangled photon pair excitation and time-frequency-filtered multidimensional photon correlation spectroscopy as a probe for dissipative exciton kinetics},
  author={Debnath, Arunangshu and Mukamel, Shaul},
  journal={The Journal of Chemical Physics},
  volume={165},
  number={12},
  year={2026},
  publisher={AIP Publishing}
}

@article{debnath2026photon,
  title={Photon entanglement-enhanced multidimensional spectroscopy of exciton correlations in photosynthetic aggregates},
  author={Debnath, Arunangshu and Mukamel, Shaul},
  journal={The Journal of Chemical Physics},
  volume={164},
  number={13},
  pages={134306},
  year={2026},
  publisher={AIP Publishing LLC}
}

@article{debnath2026coherent,
  title={Coherent nonlinear optical probes for cavity-dressed vibrational mode mixing: Multidimensional double-quantum coherence and photon-echo spectroscopy},
  author={Debnath, Arunangshu},
  journal={The Journal of Chemical Physics},
  volume={164},
  number={24},
  pages={244307},
  year={2026},
  publisher={AIP Publishing LLC}
}

@article{debnath2026nee,
author = {Arunangshu Debnath },
title = {Quantum control strategies for the nonlinear optical response of excitons via kinetic equations},
journal = {ChemRxiv},
volume = {2026},
number = {1130},
pages = {},
year = {2026},
doi = {10.26434/chemrxiv.15013003/v1},
URL = {https://chemrxiv.org/doi/abs/10.26434/chemrxiv.15013003/v1}}

@article{qiu2026loading,
  title={Loading and Imaging Atom Arrays via Electromagnetically Induced Transparency},
  author={Qiu, Emily H and {\v{S}}umarac, Tamara and Niu, Peiran and Tsesses, Shai and Wassaf, Fadi and Spierings, David C and Chen, Meng-Wei and Uysal, Mehmet T and Bartlett, Audrey and Menssen, Adrian J and others},
  journal={PRX Quantum},
  volume={7},
  number={2},
  pages={020358},
  year={2026},
  publisher={APS}
}

@article{jiao2025single,
  title={Single photonic qutrit in a collective Rydberg polariton},
  author={Jiao, Yuechun and Hughes, Oliver DW and Festenstein, Max Z and Bai, Zhengyang and Zhao, Jianming and Li, Weibin and Weatherill, Kevin J and Adams, C Stuart},
  journal={Physical Review Research},
  volume={7},
  number={3},
  pages={033267},
  year={2025},
  publisher={APS}
}

@article{baum2022optical,
  title={Optical mode conversion via spatiotemporally modulated atomic susceptibility},
  author={Baum, Claire and Jaffe, Matt and Palm, Lukas and Kumar, Aishwarya and Simon, Jonathan},
  journal={Optics Express},
  volume={31},
  number={1},
  pages={528--535},
  year={2022},
  publisher={Optica Publishing Group}
}

@article{georgakopoulos2019theory,
  title={Theory of interacting cavity Rydberg polaritons},
  author={Georgakopoulos, Alexandros and Sommer, Ariel and Simon, Jonathan},
  journal={Quantum Science and Technology},
  volume={4},
  number={1},
  pages={014005},
  year={2019},
  publisher={IOP Publishing}
}
\end{document}